%% file: main.tex
\documentclass[reprint,amsmath,amssymb,aps,prl,floatfix,longbibliography]{revtex4-2}
\input{packages}
\begin{document}
\title{Prior Entanglement Cannot Enhance Logarithmic-Negativity Generation}
\author{Tommaso Brambilla}
\email{tommaso.brambilla02@universitadipavia.it}
\author{Paolo Perinotti}
\email{paolo.perinotti@unipv.it}
\affiliation{Department of Physics, University of Pavia, via Bassi 6, 27100 Pavia, Italy}

\begin{abstract}
We prove that prior shared entanglement cannot enhance the logarithmic-negativity entangling capacity of any finite-dimensional bipartite unitary, resolving a conjecture of Campbell (2010). Even allowing for arbitrary mixed inputs and local ancillae, the maximal net gain is attained on a pure product state. The capacity equals the channel logarithmic negativity and admits an exact semidefinite formulation. The proof combines the geometry of the nuclear-norm unit ball with a factorization of the diamond norm of partially transposed two-sided multiplication.
\end{abstract}

\maketitle
\input{sections/Introduction2}
\input{sections/Geometry}
\input{sections/Capacity}
\input{sections/Discussion}

\input{sections/References}
\onecolumngrid
\clearpage
\setcounter{secnumdepth}{1}
\appendix
\input{sections/Appendix}
\end{document}

%% file: packages.tex
\usepackage{bm,graphicx,mathtools,tikz,amsthm,microtype,hyperref}
\usetikzlibrary{arrows.meta,positioning}
\newcommand{\ket}[1]{|#1\rangle}
\newcommand{\bra}[1]{\langle #1|}
\newcommand{\Tr}{\operatorname{Tr}}
\newcommand{\Ad}{\operatorname{Ad}}
\newcommand{\pr}[1]{\ket{#1}\!\bra{#1}}

\newcommand{\A}{\mathcal A}
\newtheorem{theorem}{Theorem}

\newtheorem{lemma}{Lemma}

\hypersetup{hidelinks}

%% file: sections/Introduction2.tex
\textit{Introduction.---} Entanglement is a fundamental resource in quantum information
science, underpinning protocols for quantum communication \cite{BennettTeleportation} and models of quantum computation \cite{RaussendorfBriegel,JozsaLinden}. Quantifying this resource has been a central problem in quantum information theory since its early developments. While the entanglement of bipartite pure states is naturally quantified by the von Neumann entropy of either subsystem \cite{BennettBernsteinPopescuSchumacher}, several inequivalent measures have been introduced for mixed states, including the entanglement of formation and distillable entanglement \cite{BennettDiVincenzoSmolinWootters}, the relative entropy of entanglement \cite{VedralPlenio}, and the logarithmic negativity \cite{VidalWerner,Plenio}.

Among these measures, logarithmic negativity is particularly attractive because it is directly computable from the partial transpose of a density operator and provides an upper bound on distillable entanglement \cite{VidalWerner}. It vanishes precisely on states with positive partial transpose (PPT), a class that includes both separable states
and certain entangled states \cite{Plenio, Peres,HorodeckiBoundEntanglement}.

Beyond quantifying the entanglement of quantum states, an equally fundamental problem is to characterize the ability of quantum dynamics to generate this resource. Unlike the entangling power, which quantifies the average entanglement generated from a distribution of product states
\cite{ZanardiZalkaFaoro}, the entangling capacity quantifies the maximal net increase of an entanglement measure achievable in a single use of a quantum interaction, allowing for local ancillary systems \cite{BennettHarrowLeungSmolin}. Local ancillary systems can enhance entanglement generation even in the absence of prior shared entanglement \cite{KrausCirac}. A natural question is whether prior shared entanglement itself can further enhance this capacity. For the entropy of entanglement, this is indeed possible, even for two-qubit unitary gates \cite{LeiferHendersonLinden}.
Moreover, the capacities of a unitary interaction to generate and to remove entanglement need not coincide \cite{LindenSmolinWinter}. These observations reveal a nontrivial interplay between the entanglement initially available and the ability of quantum dynamics to generate it.

Remarkably, logarithmic negativity exhibits a fundamentally different behavior. In 2010, Campbell proved that prior shared entanglement cannot enhance the logarithmic-negativity entangling capacity of two-qubit gates and, more generally, of bipartite unitaries whose operator Schmidt factors are proportional to unitaries \cite[Definition~1, Eq.~(27), and Theorem~3]{Campbell}. Supported by numerical evidence for two-qutrit gates, he conjectured that this property, termed resource
independence, holds for every bipartite unitary
\cite[Sec.~VII]{Campbell}.

The problem also arises naturally in the resource theory of quantum dynamics
\cite{NielsenEtAl,KaurWilde,DasBaumlWilde}.
Norms involving transposition have long played an important role in the study of quantum communication, notably in the transpose bound on quantum channel capacities \cite{HolevoWerner}. In particular, the logarithmic negativity of a bipartite quantum channel, defined through the diamond norm of its partially transposed map
\cite[Sec.~IV.C]{GourScandolo}
\cite[Sec.~4.5]{BaumlDasWangWilde}, provides an upper bound on the net logarithmic negativity generated by the channel. Whether this bound can always be attained without prior shared entanglement remained an open question for unitary dynamics.

Here we resolve Campbell's conjecture for arbitrary
finite-dimensional bipartite unitaries. We prove that the maximal net increase of logarithmic negativity, even when arbitrary mixed states and local ancillary systems are allowed, is attained on a pure product state across the extended bipartition. Consequently, prior shared entanglement cannot enhance logarithmic-negativity generation. Furthermore, the resulting capacity coincides exactly with the channel logarithmic negativity, providing the latter with a direct operational interpretation for unitary dynamics.

We first develop a geometric characterization of pure-state logarithmic-negativity generation in terms of the distortion of the nuclear-norm unit ball. We then establish a general factorization theorem for the diamond norm of partially transposed two-sided multiplication, valid for arbitrary linear operators. Combining these results, we establish resource independence for arbitrary bipartite unitaries and obtain an exact semidefinite formulation of their entangling capacity. Finally, we discuss the consequences of this characterization, including bounds in terms of the operator Schmidt rank, additivity under parallel composition, and subadditivity under sequential composition of quantum gates.

%% file: sections/Geometry.tex
\par
\textit{Entangling capacities.---}
Let $\mathcal H_A$ and $\mathcal H_B$ be complex Hilbert spaces of finite dimensions $d_A$ and $d_B$, respectively, and let $U$ be a unitary on
$\mathcal H_A\otimes\mathcal H_B$. Alice and Bob may each use an arbitrary finite-dimensional
ancillary system, denoted by $A'$ and $B'$. We set
\begin{equation}
 X=AA',\qquad Y=BB',\qquad
 K=U_{AB}\otimes I_{A'B'},
 \label{eq:systems}
\end{equation} where tensor factors are identified by their subsystem labels. We use the same labels for the corresponding Hilbert spaces and evaluate entanglement across $X:Y$. All logarithms are base two. We write $\Gamma_Y$ for partial transposition on Bob's entire local space $Y$, in a fixed basis of $B$ tensored with a fixed basis of $B'$, and denote the logarithmic negativity by
\begin{equation}
 E_{\mathrm{LN}}(\rho)
 :=\log\|\Gamma_Y(\rho)\|_{S_1},
 \label{eq:LN}
\end{equation} where
$\|Z\|_{S_1}=\Tr\sqrt{Z^\dagger Z}$ is the sum of the singular values of $Z$ (the trace norm). Logarithmic negativity is invariant under local unitaries and satisfies $E_{\mathrm{LN}}(\rho)=0$ if and only if $\Gamma_Y(\rho)\geq 0$. In particular, it vanishes on all separable states. Although it is an entanglement monotone, it is not convex \cite{VidalWerner,Plenio}.

Following Campbell \cite[Eqs.~(1)--(5)]{Campbell},
we distinguish the separable-input capacity and the
resource-assisted capacity,
\begin{equation}
 \mathcal E_{\mathsf{Sep}}(U)
 :=\sup_{A',B',\\ \sigma\in\mathsf{Sep}(X:Y)}
 E_{\mathrm{LN}}(K\sigma K^\dagger),
 \label{eq:Csep}
\end{equation}
\begin{equation}
 \mathcal E(U)
 :=\sup_{A',\, B', \, \rho}
 \left[
 E_{\mathrm{LN}}(K\rho K^\dagger)
 -E_{\mathrm{LN}}(\rho)
 \right].
 \label{eq:Call}
\end{equation} Here $\mathsf{Sep}(X:Y)$ is the convex hull of pure product projectors, $\rho$ ranges over all density operators on $X\otimes Y$, and both suprema allow all finite ancillary dimensions.

Since every separable input has zero logarithmic negativity, it follows immediately that
$\mathcal E(U)\geq\mathcal E_{\mathsf{Sep}}(U)$. Resource independence is the assertion that the reverse inequality also holds, namely, $\mathcal E(U)=\mathcal E_{\mathsf{Sep}}(U)$. Our main result establishes this equality for every finite-dimensional bipartite unitary. Moreover, we show that both capacities are attained on a pure product state across $X:Y$, for which ancillary dimensions $d_{A'}=d_A$ and $d_{B'}=d_B$ suffice.

\textit{Geometry of product vectors.---} Fix orthonormal product bases of $X$ and $Y$, built from bases of their physical and ancillary factors. For a bipartite vector $\ket{\psi}=\sum_{ij}M_{ij}\ket{i}_X\ket{j}_Y$, denote its coefficient matrix by $M_\psi$. This correspondence is a linear isometry: $\|\psi\|_2=\|M_\psi\|_{S_2}$, where $\|\cdot\|_2$ is the vector Hilbert norm and $\|M\|_{S_2}=(\Tr M^\dagger M)^{1/2}$ is the Hilbert--Schmidt norm. In particular, if $\psi$ is a unit vector, the squared singular values of $M_\psi$ are the Schmidt probabilities of $\psi$. The set of normalized product vectors,
\begin{equation}
 \A_{X:Y}:=\{a\otimes b:\|a\|_2=\|b\|_2=1\},
 \label{eq:atoms}
\end{equation} corresponds to the rank-one matrices of Hilbert--Schmidt norm one. The nuclear norm admits the atomic representation
\begin{equation}
 \|M_\psi\|_{S_1}=\min_{\psi=\sum_j c_j a_j\otimes b_j}\sum_j|c_j|=:\|\psi\|_1,
 \label{eq:atomic}
\end{equation} where $a_j,b_j$ are unit vectors. Indeed, the triangle inequality gives the lower bound on every decomposition cost, and the Schmidt decomposition attains it. This is the product-vector instance of the atomic-gauge construction \cite[Secs.~2.1 and 5.2.1]{Regula}. The vector norm $\|\cdot\|_1$ is understood with respect to the bipartition under consideration. Its unit ball is precisely the convex hull of $\A_{X:Y}$, which corresponds to the nuclear--norm unit ball under the coefficient--matrix identification.

In this representation, any linear operator $K$ on $X\otimes Y$ induces a linear map $\mathcal L_K$ on rectangular matrices, defined by $\mathcal L_K(M_\psi)=M_{K\psi}$. When $K$ is unitary, $\mathcal L_K$ is a Hilbert--Schmidt isometry, but it does not in general preserve the nuclear norm. The induced nuclear norm
\begin{equation}
 \begin{aligned}
 \|\mathcal L_K\|_1 :=\max_{M\ne0}
 \frac{\|\mathcal L_K(M)\|_{S_1}}{\|M\|_{S_1}} =\max_{\psi\ne0}
 \frac{\|K\psi\|_1}{\|\psi\|_1}
 \end{aligned}
 \label{eq:induced}
\end{equation}
is the induced $S_1\to S_1$ norm and the smallest non-negative dilation factor such that the dilated nuclear-norm unit ball contains the image of the original unit ball under $\mathcal L_K$. The atomic representation immediately gives the following identity.
\begin{lemma}\label{lem:atomic}
 For any linear $K$ on $X\otimes Y$,
 \begin{equation}
  \|\mathcal L_K\|_1=\max_{a\otimes b\in\A_{X:Y}}\|M_{K(a\otimes b)}\|_{S_1}.
  \label{eq:atomopt}
 \end{equation}
\end{lemma}
\begin{proof}
By linearity of $\mathcal L_K$ and convexity of the nuclear norm, the function $M\mapsto\|\mathcal L_K(M)\|_{S_1}$ is convex. Since the nuclear-norm unit ball is precisely the convex hull of the coefficient matrices of $\A_{X:Y}$, its maximum over the unit ball coincides with its maximum over these matrices. The claim then follows from Eq.~\eqref{eq:induced}.
\end{proof}

For a normalized pure state, the partial transpose of its projector has singular values $s_i(M_\psi)s_j(M_\psi)$ for all pairs of Schmidt labels $i,j$, including multiplicities and with additional zero singular values if necessary. Consequently \cite[Proposition~8]{VidalWerner},
\begin{equation}
 E_{\mathrm{LN}}(\pr{\psi})=2\log\|M_\psi\|_{S_1}.
 \label{eq:pureLN}
\end{equation} The spectral calculation is recalled in Appendix~\ref{app:pure}. For unitary $K$, the homogeneity of the quotient in Eq.~\eqref{eq:induced} implies that $2\log\|\mathcal L_K\|_1$ is the maximal pure--state gain of logarithmic negativity for the fixed ancillary dimensions. Lemma~\ref{lem:atomic} proves that this gain is attained on a product vector across the extended cut.

To compare capacities with unrestricted ancillary dimensions, introduce the stabilized distortion
\begin{equation}
 \kappa_1(U):=\sup_{A',B'}\|\mathcal L_{U\otimes I_{A'B'}}\|_1.
 \label{eq:kappa}
\end{equation}
This definition also applies to arbitrary linear operators $U$ on $AB$. Although it involves a supremum over all finite local ancillas, $\kappa_1(U)$ is a finite-dimensional maximum. Indeed, by Lemma~\ref{lem:atomic}, the optimization can be restricted to product vectors $a\otimes b$. The Schmidt rank of $a$ across $A:A'$ is at most $d_A$, and that of $b$ across $B:B'$ is at most $d_B$. Compressing the ancillary supports therefore preserves the input and output Schmidt spectra across $X:Y$, because $K$ acts trivially on these supports. The maximum in Eq.~\eqref{eq:kappa} is thus attained with $d_{A'}=d_A$ and $d_{B'}=d_B$ (Appendix~\ref{app:compression}). For unitary $U$, in particular, $1\leq\kappa_1(U)\leq\min(d_A,d_B)$, since a normalized output has nuclear norm at least one and, in the compressed dimensions, at most the square root of its Schmidt rank, which is at most $\min(d_A^2,d_B^2)$.

Returning to unitary $U$, for a separable state $\sigma=\sum_j t_j\pr{a_j\otimes b_j}$, with $t_j\geq0$, $\sum_j t_j=1$, and $a_j,b_j$ normalized, linearity of the partial transpose and the triangle inequality give
\begin{equation}
 \|\Gamma_Y(K\sigma K^\dagger)\|_{S_1}
 \leq\sum_j t_j\|M_{K(a_j\otimes b_j)}\|_{S_1}^2
 \leq\kappa_1(U)^2.
 \label{eq:sepbound}
\end{equation} The bound is attained by the maximizing product vector. Hence
\begin{equation}
 \mathcal E_{\mathsf{Sep}}(U)=2\log\kappa_1(U).
 \label{eq:sep}
\end{equation} Thus the separable-input capacity and the maximal pure-state gain already coincide. The remaining question is whether mixed inputs can yield a larger net gain.

%% file: sections/Capacity.tex
\par
\textit{Partially transposed two-sided multiplication.---} For arbitrary linear operators $U,V$ on $AB$, introduce the linear map on operators on $AB$
\begin{equation}
 \mathcal Q_{U,V}(Z):=\Gamma_B\bigl(U\Gamma_B(Z)V^\dagger\bigr),
 \label{eq:Q}
\end{equation} where $\Gamma_B$ transposes only $B$. For $K=U\otimes I_{A'B'}$ and $L=V\otimes I_{A'B'}$, define $\mathcal Q_{K,L}$ on operators on $XY$ by $\mathcal Q_{K,L}(Z):=\Gamma_Y(K\Gamma_Y(Z)L^\dagger)$, where $Y=BB'$. Since transposition on $B'$ commutes with the two-sided multiplication on $AB$ and squares to the identity,
\begin{equation}
 \mathcal Q_{K,L}=\mathcal Q_{U,V}\otimes\mathrm{id}_{A'B'}.
 \label{eq:Qextension}
\end{equation} 

For an arbitrary operator $Z$ on $X$, introduce the linear identification
\begin{equation}\label{eq:dket}
 \mathcal W(Z):=(Z\otimes I)\sum_{i=1}^{d_X}\ket{i,i}_{X_1X_2},
\end{equation} where $X_1=X$, $X_2$ is a replica of $X_1$, and the sum is taken over a fixed orthonormal basis of $X$. A straightforward calculation allows one to verify that
\begin{align}
    &\mathcal W(Z^T)=E_{X_1X_2}\mathcal W(Z),\\
    &\mathcal W(AZB^\dagger)=(A\otimes\overline B)\mathcal W(Z),\label{eq:dketun}
\end{align} where $T$ denotes transposition in the chosen basis and $E_{X_1X_2}$ is the swap operator between $X_1$ and $X_2$.

\begin{figure}[t]
\centering
\definecolor{CrossTeal}{HTML}{0D9488}
\definecolor{CrossSlate}{HTML}{64748B}
\definecolor{GateBlue}{HTML}{2563EB}
\definecolor{GateFill}{HTML}{DBEAFE}
\definecolor{GateText}{HTML}{1E40AF}

\begin{tikzpicture}[
    x=1.25cm,
    y=1.25cm,
    font=\small,
    subsystem/.style={
        circle,
        minimum size=.75cm,
        inner sep=0pt,
        thick
    },
    gate/.style={
        draw=GateBlue,
        fill=GateFill,
        text=GateText,
        rounded corners=2pt,
        minimum width=.95cm,
        minimum height=.58cm,
        thick
    }
]

\draw[
    CrossTeal!65,
    fill=CrossTeal!6,
    rounded corners=4pt
] (-3.15,-1.03) rectangle (-.18,1.03);

\draw[
    CrossSlate!65,
    fill=CrossSlate!7,
    rounded corners=4pt
] (.18,-1.03) rectangle (3.15,1.03);

\node at (-1.68,1.30) {$X_1Y_2$};
\node at (1.68,1.30) {$X_2Y_1$};

\draw[densely dashed,black!40]
    (0,-1.15)--(0,1.15);

\node[
    subsystem,
    draw=CrossTeal,
    fill=CrossTeal!13
] (x1) at (-1.85,.50) {$X_1$};

\node[
    subsystem,
    draw=CrossSlate,
    fill=CrossSlate!13
] (y1) at (1.85,.50) {$Y_1$};

\node[
    subsystem,
    draw=CrossTeal,
    fill=CrossTeal!13
] (y2) at (-1.85,-.50) {$Y_2$};

\node[
    subsystem,
    draw=CrossSlate,
    fill=CrossSlate!13
] (x2) at (1.85,-.50) {$X_2$};

\node[gate] (k) at (0,.50) {$K$};
\node[gate] (l) at (0,-.50) {$\overline L$};

\draw[semithick] (x1)--(k)--(y1);
\draw[semithick] (y2)--(l)--(x2);

\end{tikzpicture}
\caption{Crossed vectorization. The shaded blocks represent the two Schmidt subsystems of $\mathcal V(Z)$. The operators $K$ and $\overline L$ act on disjoint systems, both across the bipartition.}
\label{fig:cross}
\end{figure}
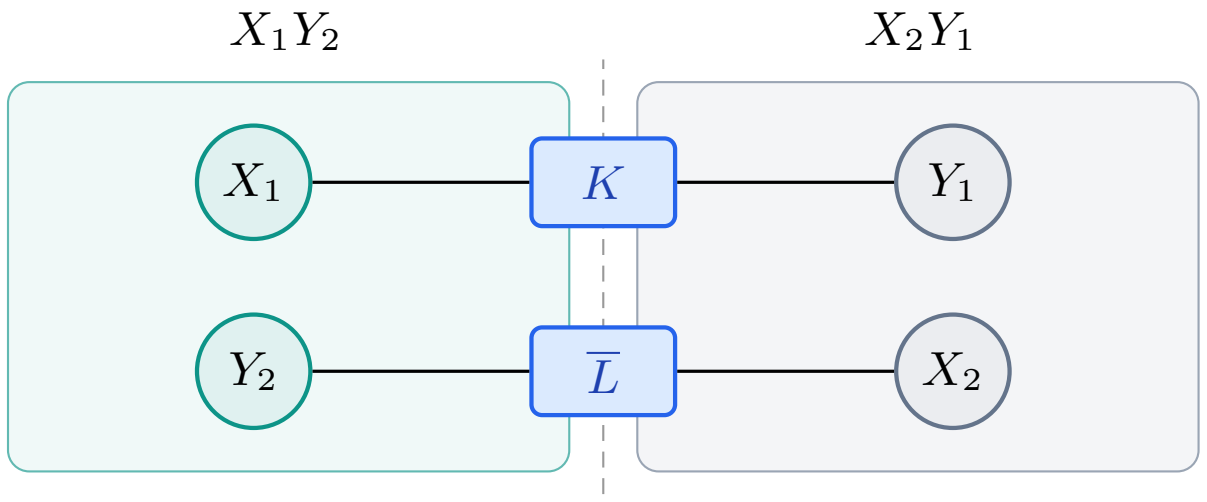

Use now the fixed product bases of $X$ and $Y$, and let $X_1,Y_1$ and $X_2,Y_2$ be two copies of the corresponding systems. Notice that, for an operator $Z$ on $X\otimes Y$,
\begin{align}
    \mathcal W(Z)=(\mathcal W_X\otimes\mathcal W_Y)(Z),
\end{align} where $\mathcal W_X$ and $\mathcal W_Y$ are the vectorization maps on $X$ and $Y$, respectively, and tensor factors are identified by their subsystem labels, and also
\begin{align}
    \mathcal W(\Gamma_Y(Z))=(I_{X_1X_2}\otimes E_{Y_1Y_2})\mathcal W(Z),
\end{align} where $\Gamma_Y$ denotes partial transposition on $Y$ and $E_{Y_1Y_2}$ is the swap operator between $Y_1$ and $Y_2$. For operators $Z$ on $X\otimes Y$, we now define the linear map
\begin{align}
    \mathcal V(Z)\coloneqq \mathcal W(\Gamma_Y(Z)).
    \label{eq:J}
\end{align}
The defining feature of this identification is that the row indices of $Z$ belong to $X_1Y_2$ and the column indices to $X_2Y_1$.
Thus its coefficient matrix across the crossed cut $(X_1Y_2):(X_2Y_1)$ is exactly $Z$. By Eq.~\eqref{eq:atomic}, $\|\mathcal V(Z)\|_1=\|Z\|_{S_1}$, where the vector norm is taken with respect to the crossed cut.
Since $\Gamma_Y$ is involutive, Eq.~\eqref{eq:dketun} gives
\begin{equation}
 \begin{aligned}
 \mathcal V(\mathcal Q_{K,L}(Z))
 &=\mathcal W(K\Gamma_Y(Z)L^\dagger)\\
 &=(K_{X_1Y_1}\otimes
 \overline L_{X_2Y_2})\mathcal V(Z),
 \end{aligned}
 \label{eq:cross}
\end{equation}
where $\overline L$ denotes entrywise conjugation in the chosen bases. The two operators $K$ and $\overline L$ act on disjoint systems, but both act across the crossed cut (Fig.~\ref{fig:cross}).

For any linear map $\Phi$ on operators on $AB$, its diamond norm is defined as \cite[Definition~3.43]{Watrous}
\begin{equation}
 \|\Phi\|_{\diamond}:=\sup_{m\geq1}
 \|\Phi\otimes\mathrm{id}_m\|_{S_1\to S_1},
 \label{eq:stmap}
\end{equation}
where $\mathrm{id}_m$ acts on $m\times m$ matrices. The supremum is unchanged if the reference is split into two local ancillas, since it can also be assigned entirely to one party. 

\begin{theorem}\label{thm:factor}
For any linear operators $U,V$ on a finite-dimensional bipartite Hilbert space,
\begin{equation}
 \|\mathcal Q_{U,V}\|_\diamond=\kappa_1(U)\kappa_1(V).
 \label{eq:factor}
\end{equation} The diamond norm is attained on a rank-one product operator of unit trace norm across $AA':BB'$, with $d_{A'}=d_A$ and $d_{B'}=d_B$. In particular, when $U=V$, one has $\|\mathcal Q_{U,U}\|_\diamond=\kappa_1(U)^2$, and the maximizer can be chosen to be a pure product state.
\end{theorem}
\begin{proof}
With respect to the crossed cut, the action of $K_{X_1Y_1}$ has $Y_2$ and $X_2$ as additional local ancillas, while that of $\overline L_{X_2Y_2}$ has $Y_1$ and $X_1$ as additional local ancillas, with the parties exchanged. Since exchanging the parties and taking entrywise complex conjugates preserve the nuclear norm, the stabilized distortion of $\overline V$ in reversed party order is $\kappa_1(V)$. Hence, by Eqs.~\eqref{eq:kappa} and \eqref{eq:cross},
\begin{equation}
 \begin{aligned}
 \|\mathcal Q_{K,L}(Z)\|_{S_1}
 &=\|(K\otimes\overline L)\mathcal V(Z)\|_1\\
 &\leq\kappa_1(V)
 \|(K\otimes I)\mathcal V(Z)\|_1\\
 &\leq\kappa_1(U)\kappa_1(V)
 \|\mathcal V(Z)\|_1\\
 &=\kappa_1(U)\kappa_1(V)\|Z\|_{S_1}.
 \end{aligned}
 \label{eq:crossbound}
\end{equation} By Eq.~\eqref{eq:Qextension}, this proves the upper bound uniformly over all reference dimensions, without assuming positivity or Hermiticity of $Z$.

For the reverse inequality, take any two nonzero vectors $x,y$ on $XY$ and set $Z=\Gamma_Y(\ket x\!\bra y)$. Then
\begin{equation}
 \|\Gamma_Y(\ket x\!\bra y)\|_{S_1}
 =\|M_x\|_{S_1}\|M_y\|_{S_1}.
 \label{eq:rankone}
\end{equation}
Indeed, $\mathcal V(\Gamma_Y(\ket x\!\bra y))=x\otimes\overline y$ in ordinary copy order. Its crossed coefficient matrix is $M_x\otimes\overline{M_y}^{\,T}$, up to permutations of the local basis indices. The singular values of a tensor product are pairwise products, as follows by tensoring the singular value decompositions. This gives Eq.~\eqref{eq:rankone}, including for rectangular matrices. Since $\mathcal Q_{K,L}(Z)=\Gamma_Y(\ket{Kx}\!\bra{Ly})$, we have
\begin{equation}
 \frac{\|\mathcal Q_{K,L}(Z)\|_{S_1}}{\|Z\|_{S_1}}
 =\frac{\|M_{Kx}\|_{S_1}}{\|M_x\|_{S_1}}
  \frac{\|M_{Ly}\|_{S_1}}{\|M_y\|_{S_1}}.
 \label{eq:lowerfactor}
\end{equation} The two vector optimizations are independent. By Lemma~\ref{lem:atomic} and ancillary compression, $x=a\otimes b$ and $y=c\otimes d$ may be chosen as normalized product vectors maximizing their respective quotients, in the same ancillary dimensions $d_{A'}=d_A$ and $d_{B'}=d_B$. Equation~\eqref{eq:lowerfactor} then proves the reverse inequality. The maximizing operator is therefore $Z=\ket a\!\bra c\otimes \ket{\overline d}\!\bra{\overline b}$, a rank-one product operator satisfying $\|Z\|_{S_1}=1$. When $U=V$, the two optimizations coincide and one may choose $x=y$, so that $Z$ is a pure product state.
\end{proof}

\textit{Resource independence of logarithmic negativity.---} For $U=V$ unitary, the map in Eq.~\eqref{eq:Q} is $\Gamma_B\circ\Ad_U\circ\Gamma_B$, where $\Ad_U(Z):=UZU^\dagger$. Such maps were studied in Refs.~\cite{KaoChou,GourScandolo,BaumlDasWangWilde}. In particular, the logarithm of its diamond norm is the channel logarithmic negativity \cite[Sec.~IV.C]{GourScandolo}. 
We now show that the factorization theorem and the convex geometry of the nuclear-norm ball imply the desired saturation, including for mixed inputs.

\begin{theorem}\label{thm:main}
 For every finite-dimensional bipartite unitary $U$,
 \begin{equation}
  \mathcal E(U)=\mathcal E_{\mathsf{Sep}}(U)=2\log\kappa_1(U).
  \label{eq:main}
 \end{equation}
 Moreover,
 \begin{equation}
 \|\Gamma_B\circ\Ad_U\circ\Gamma_B\|_\diamond=\kappa_1(U)^2.
 \label{eq:diamond}
 \end{equation}
 Both capacities and the diamond norm admit pure product optimizers across $AA':BB'$, with $d_{A'}=d_A$ and $d_{B'}=d_B$.
\end{theorem}

\begin{proof}
Theorem~\ref{thm:factor} with $V=U$ gives Eq.~\eqref{eq:diamond}, since $\mathcal Q_{U,U}=\Gamma_B\circ\Ad_U\circ\Gamma_B$. For any density operator $\rho$ and arbitrary finite local ancillas, applying Eq.~\eqref{eq:crossbound} to $Z=\Gamma_Y(\rho)$ gives
\begin{equation}
 \frac{\|\Gamma_Y(K\rho K^\dagger)\|_{S_1}}
 {\|\Gamma_Y(\rho)\|_{S_1}}
 \leq\kappa_1(U)^2.
 \label{eq:ratio}
\end{equation} Taking the logarithm and supremum gives $\mathcal E(U)\leq2\log\kappa_1(U)=\mathcal E_{\mathsf{Sep}}(U)$ by Eq.~\eqref{eq:sep}. The reverse inequality is immediate.

Let $\sigma_\star$ be a pure product state attaining the separable-input capacity with $d_{A'}=d_A$ and $d_{B'}=d_B$. Then $\sigma_\star$ attains both capacities, and $Z=\Gamma_Y(\sigma_\star)$ is a pure product state satisfying $\|Z\|_{S_1}=1$ and
\[
 \|\mathcal Q_{K,K}(Z)\|_{S_1}
 =\|\Gamma_Y(K\sigma_\star K^\dagger)\|_{S_1}
 =\kappa_1(U)^2.
\] Thus $Z$ also attains the diamond norm.
\end{proof}

This establishes the unitary resource-independence conjecture of Ref.~\cite[Secs.~VII and IX]{Campbell}. The bound is uniform over all finite local ancillary dimensions and holds for every density operator, including mixed entangled inputs.

%% file: sections/Discussion.tex
\par
\textit{Discussion.---} Theorem~\ref{thm:main} provides an exact operational interpretation of the channel logarithmic negativity for unitary dynamics: it equals the maximal net increase in state logarithmic negativity achievable in a single use of the unitary, without requiring any prior shared entanglement. In particular, the product projector $Z=\Gamma_Y(\sigma_\star)$ that attains the diamond norm is positive, and its partial transpose $\Gamma_Y(Z)=\sigma_\star$ is also a physical product input. Hence Campbell's stabilized dual bound is tight. The diamond-norm characterization gives a semidefinite-programming formulation of the common capacity \cite[Sec.~III]{WatrousSDP}, see also Ref.~\cite[Proposition~1]{BaumlDasWangWilde}; an explicit program is given in Appendix~\ref{app:sdp}.

Two further consequences follow from the product geometry. First, let $r(U)$ be the operator Schmidt rank of $U$ \cite{NielsenEtAl}, i.e., the minimum number of product operators in an expansion $U=\sum_{j=1}^{r(U)} A_j\otimes B_j$. Then $K(a\otimes b)$ is a sum of at most $r(U)$ product vectors across the extended cut. Cauchy--Schwarz on its normalized Schmidt vector gives
\begin{equation}
 0\leq\mathcal E(U)\leq\log r(U)\leq2\log\min(d_A,d_B).
 \label{eq:rankbound}
\end{equation}
Second, the stabilized distortion is multiplicative for independent bipartite gates. Product optimizers provide $\kappa_1(U\otimes V)\geq\kappa_1(U)\kappa_1(V)$ by multiplicativity of the nuclear norm on matrix tensor products. In the opposite direction one may regard $U\otimes V$ as two successive gates, treating the local systems of the inactive gate as ancillary systems. Submultiplicativity of the induced norm then yields the reverse bound. Thus, for the Alice--Bob partition with corresponding local systems grouped together,
\begin{equation}
 \mathcal E(U\otimes V)=\mathcal E(U)+\mathcal E(V).
 \label{eq:add}
\end{equation}
The same equality holds for $\mathcal E_{\mathsf{Sep}}$. This argument is the norm-geometric counterpart of the usual capacity-additivity argument \cite{BennettHarrowLeungSmolin}. Submultiplicativity of the stabilized distortion also gives $\mathcal E(UV)\leq\mathcal E(U)+\mathcal E(V)$ for composable gates.

Resource independence holds also at every fixed pair of ancillary dimensions $d_{A'}\geq d_A$ and $d_{B'}\geq d_B$: the optimal compressed product input embeds locally into these spaces, while Theorem~\ref{thm:factor} is uniform in the ancillary dimensions. The argument does not establish mixed-state resource independence at smaller fixed ancillary dimensions, although Lemma~\ref{lem:atomic} gives pure-state resource independence for every such choice. Maximally entangled local preparations need not be optimal, as the examples of Ref.~\cite[Sec.~VIII]{Campbell} demonstrate. Theorem~\ref{thm:main} does not assert resource independence for arbitrary completely positive trace-preserving maps or for the von Neumann entropy: the product-input optimization in Lemma~\ref{lem:atomic} uses the nuclear norm, and the crossed action for a general channel with several Kraus operators is a sum rather than a single tensor product.\par
In summary, crossed vectorization controls the net gain on all mixed inputs, while the convex hull of product vectors gives an attaining preparation with no prior shared entanglement. The resulting equality with the channel logarithmic negativity establishes resource independence for arbitrary finite-dimensional unitary gates.

%% file: sections/Appendix.tex
\section{Pure-state partial transpose}\label{app:pure}

The singular-value formula underlying Eq.~\eqref{eq:pureLN} is standard \cite[Proposition~8]{VidalWerner}; we recall it to fix the conventions used in the proof. Let $\ket{\psi}=\sum_{j=1}^r s_j\ket{u_j}_X\ket{v_j}_Y$ be a Schmidt decomposition of a unit vector, with $s_j>0$, $\sum_j s_j^2=1$, and both local families orthonormal. The bar denotes complex conjugation relative to the basis defining $\Gamma_Y$. Then
\begin{equation}
 \Gamma_Y(\pr{\psi})=\sum_{i,j=1}^r s_i s_j
 \ket{u_i}\!\bra{u_j}\otimes
 \ket{\overline v_j}\!\bra{\overline v_i}.
\end{equation} On the span of $\ket{u_i}\ket{\overline v_i}$, the corresponding eigenvalue is $s_i^2$. For $i<j$, the two vectors $\ket{u_i}\ket{\overline v_j}$ and $\ket{u_j}\ket{\overline v_i}$ span an invariant subspace on which the matrix is $s_i s_j\left(\begin{smallmatrix}0&1\\1&0\end{smallmatrix}\right)$, with eigenvalues $\pm s_i s_j$. The operator vanishes on the orthogonal complement. Its trace norm is consequently
\begin{equation}
 \|\Gamma_Y(\pr{\psi})\|_{S_1}
 =\sum_i s_i^2+2\sum_{i<j}s_i s_j
 =\left(\sum_i s_i\right)^2
 =\|M_\psi\|_{S_1}^2.
\end{equation} This derivation also shows that local isometries, which preserve the nonzero Schmidt coefficients, preserve the pure-state logarithmic negativity. The result is independent of the local basis used for partial transposition.

\section{Compression of the local ancillary spaces}\label{app:compression}
Let $a\in\mathcal H_A\otimes\mathcal H_{A'}$ and
$b\in\mathcal H_B\otimes\mathcal H_{B'}$ be normalized. By the Schmidt decomposition relative to $A:A'$ and $B:B'$, there exist subspaces
$R_A\subseteq\mathcal H_{A'}$ and
$R_B\subseteq\mathcal H_{B'}$ of dimensions
$r_A\leq d_A$ and $r_B\leq d_B$ such that
$a\in\mathcal H_A\otimes R_A$ and
$b\in\mathcal H_B\otimes R_B$. The extended linear operator $K$ preserves $(\mathcal H_A\otimes R_A)\otimes (\mathcal H_B\otimes R_B)$, since it is the identity on the ancillary factors.
Let $J_A:R_A\to\mathbb C^{d_A}$ and
$J_B:R_B\to\mathbb C^{d_B}$ be isometries. Then
\begin{equation}
 (U\otimes I_{\mathbb C^{d_A}\otimes\mathbb C^{d_B}})
 (I_A\otimes J_A\otimes I_B\otimes J_B)(a\otimes b) = 
 (I_A\otimes J_A\otimes I_B\otimes J_B)
 K(a\otimes b).
\end{equation} The local isometries preserve all nonzero Schmidt coefficients across the Alice--Bob cut. Thus every value in the product-input optimization, irrespective of the initial ancillary dimensions, occurs with ancillary dimensions $d_A,d_B$. The reverse inclusion is immediate. The product of these two local unit spheres is compact and the nuclear norm of the output is continuous, so the optimum is attained. By Lemma~\ref{lem:atomic}, the conclusion applies to the stabilized distortion itself, not just to a lower bound obtained from product inputs.



\section{Semidefinite formulation of the common capacity}\label{app:sdp}
Let $H=\mathcal H_A\otimes\mathcal H_B$, $D=d_A d_B$, and let $R$ be a copy of $H$. Define $\Phi=\Gamma_B\circ\Ad_U\circ\Gamma_B$ and its unnormalized Choi matrix by $J(\Phi)=(\Phi\otimes\mathrm{id}_R)(\Omega)$, with $\Omega=\sum_{i,j=1}^D\ket i\!\bra j\otimes\ket i\!\bra j$. Since $\Phi$ preserves Hermiticity, $J(\Phi)$ is Hermitian. The standard diamond-norm semidefinite program \cite[Proposition~1]{BaumlDasWangWilde} has value $\kappa_1(U)^2$ in the unitary case:
\begin{equation}
 \max_{W,\tau}\ \Tr[J(\Phi)W],\qquad
 \tau\geq0,\quad\Tr\tau=1,\quad W=W^\dagger,\quad -I_H\otimes\tau\leq W\leq I_H\otimes\tau.
 \label{eq:sdp}
\end{equation}
Here $\tau$ acts on $R$ and $W$ on $H\otimes R$; inequalities are in the positive-semidefinite order. The common capacity is the base-two logarithm of this optimum. For completeness, the proof of Eq.~\eqref{eq:diamond} shows that the diamond norm is attained on a pure input with a reference of dimension $D$. Every such vector is, up to a unitary on $R$, of the form $(I_H\otimes\sqrt{\tau})\sum_i\ket i_H\ket i_R$ for a density operator $\tau$ on $R$, by polar decomposition of the transpose of its coefficient matrix. Hence its output trace norm is $\|(I_H\otimes\sqrt{\tau})J(\Phi)(I_H\otimes\sqrt{\tau})\|_{S_1}$. For a Hermitian matrix $Z$, the spectral decomposition gives $\|Z\|_{S_1}=\max_{-I\leq F\leq I}\Tr(FZ)$ over Hermitian $F$. Substituting $W=(I_H\otimes\sqrt{\tau})F(I_H\otimes\sqrt{\tau})$ yields the two inequalities in Eq.~\eqref{eq:sdp}. Conversely, these inequalities force $W$ to vanish on the kernel of $I_H\otimes\tau$, including its off-diagonal blocks: each positive operator $I_H\otimes\tau\pm W$ has zero quadratic form there, so annihilates that kernel. Inverting $I_H\otimes\sqrt{\tau}$ on its support then gives such an $F$, extended by zero on the kernel. This proves Eq.~\eqref{eq:sdp} also for singular $\tau$, without an additional assumption on the optimizer.

%% file: main.bbl
\begin{thebibliography}{99}

\bibitem{BennettTeleportation}
C. H. Bennett, G. Brassard, C. Cr\'epeau, R. Jozsa,
A. Peres, and W. K. Wootters,
\href{https://doi.org/10.1103/PhysRevLett.70.1895}
{Teleporting an unknown quantum state via dual classical
and Einstein-Podolsky-Rosen channels},
Phys. Rev. Lett. \textbf{70}, 1895 (1993).

\bibitem{RaussendorfBriegel}
R. Raussendorf and H. J. Briegel,
\href{https://doi.org/10.1103/PhysRevLett.86.5188}
{A one-way quantum computer},
Phys. Rev. Lett. \textbf{86}, 5188 (2001).

\bibitem{JozsaLinden}
R. Jozsa and N. Linden,
\href{https://doi.org/10.1098/rspa.2002.1097}
{On the role of entanglement in quantum-computational speed-up},
Proc. R. Soc. A \textbf{459}, 2011 (2003).

\bibitem{BennettBernsteinPopescuSchumacher}
C. H. Bennett, H. J. Bernstein, S. Popescu,
and B. Schumacher,
\href{https://doi.org/10.1103/PhysRevA.53.2046}
{Concentrating partial entanglement by local operations},
Phys. Rev. A \textbf{53}, 2046 (1996).

\bibitem{BennettDiVincenzoSmolinWootters}
C. H. Bennett, D. P. DiVincenzo, J. A. Smolin,
and W. K. Wootters,
\href{https://doi.org/10.1103/PhysRevA.54.3824}
{Mixed-state entanglement and quantum error correction},
Phys. Rev. A \textbf{54}, 3824 (1996).

\bibitem{VedralPlenio}
V. Vedral and M. B. Plenio,
\href{https://doi.org/10.1103/PhysRevA.57.1619}
{Entanglement measures and purification procedures},
Phys. Rev. A \textbf{57}, 1619 (1998).

\bibitem{VidalWerner}
G. Vidal and R. F. Werner,
\href{https://doi.org/10.1103/PhysRevA.65.032314}
{Computable measure of entanglement},
Phys. Rev. A \textbf{65}, 032314 (2002).

\bibitem{Plenio}
M. B. Plenio,
\href{https://doi.org/10.1103/PhysRevLett.95.090503}
{Logarithmic negativity: A full entanglement monotone
that is not convex},
Phys. Rev. Lett. \textbf{95}, 090503 (2005).

\bibitem{Peres}
A. Peres,
\href{https://doi.org/10.1103/PhysRevLett.77.1413}
{Separability criterion for density matrices},
Phys. Rev. Lett. \textbf{77}, 1413 (1996).

\bibitem{HorodeckiBoundEntanglement}
M. Horodecki, P. Horodecki, and R. Horodecki,
\href{https://doi.org/10.1103/PhysRevLett.80.5239}
{Mixed-state entanglement and distillation:
Is there a ``bound'' entanglement in nature?},
Phys. Rev. Lett. \textbf{80}, 5239 (1998).

\bibitem{ZanardiZalkaFaoro}
P. Zanardi, C. Zalka, and L. Faoro,
\href{https://doi.org/10.1103/PhysRevA.62.030301}
{Entangling power of quantum evolutions},
Phys. Rev. A \textbf{62}, 030301(R) (2000).

\bibitem{BennettHarrowLeungSmolin}
C. H. Bennett, A. W. Harrow, D. W. Leung,
and J. A. Smolin,
\href{https://doi.org/10.1109/TIT.2003.814935}
{On the capacities of bipartite Hamiltonians
and unitary gates},
IEEE Trans. Inf. Theory \textbf{49}, 1895 (2003).

\bibitem{KrausCirac}
B. Kraus and J. I. Cirac,
\href{https://doi.org/10.1103/PhysRevA.63.062309}
{Optimal creation of entanglement using a two-qubit gate},
Phys. Rev. A \textbf{63}, 062309 (2001).

\bibitem{LeiferHendersonLinden}
M. S. Leifer, L. Henderson, and N. Linden,
\href{https://doi.org/10.1103/PhysRevA.67.012306}
{Optimal entanglement generation from quantum operations},
Phys. Rev. A \textbf{67}, 012306 (2003).

\bibitem{LindenSmolinWinter}
N. Linden, J. A. Smolin, and A. Winter,
\href{https://doi.org/10.1103/PhysRevLett.103.030501}
{Entangling and disentangling power of unitary
transformations are not equal},
Phys. Rev. Lett. \textbf{103}, 030501 (2009).

\bibitem{Campbell}
E. T. Campbell,
\href{https://doi.org/10.1103/PhysRevA.82.042314}
{Optimal entangling capacity of dynamical processes},
Phys. Rev. A \textbf{82}, 042314 (2010).

\bibitem{NielsenEtAl}
M. A. Nielsen, C. M. Dawson, J. L. Dodd, A. Gilchrist,
D. Mortimer, T. J. Osborne, M. J. Bremner, A. W. Harrow,
and A. Hines,
\href{https://doi.org/10.1103/PhysRevA.67.052301}
{Quantum dynamics as a physical resource},
Phys. Rev. A \textbf{67}, 052301 (2003).

\bibitem{KaurWilde}
E. Kaur and M. M. Wilde,
\href{https://doi.org/10.1088/1751-8121/aa9da7}
{Amortized entanglement of a quantum channel and
approximately teleportation-simulable channels},
J. Phys. A: Math. Theor. \textbf{51}, 035303 (2018).

\bibitem{DasBaumlWilde}
S. Das, S. B\"auml, and M. M. Wilde,
\href{https://doi.org/10.1103/PhysRevA.101.012344}
{Entanglement and secret-key-agreement capacities of
bipartite quantum interactions and read-only memory devices},
Phys. Rev. A \textbf{101}, 012344 (2020).

\bibitem{HolevoWerner}
A. S. Holevo and R. F. Werner,
\href{https://doi.org/10.1103/PhysRevA.63.032312}
{Evaluating capacities of bosonic Gaussian channels},
Phys. Rev. A \textbf{63}, 032312 (2001).

\bibitem{GourScandolo}
G. Gour and C. M. Scandolo,
\href{https://doi.org/10.1103/PhysRevA.103.062422}
{Entanglement of a bipartite channel},
Phys. Rev. A \textbf{103}, 062422 (2021).

\bibitem{BaumlDasWangWilde}
S. B\"auml, S. Das, X. Wang, and M. M. Wilde,
Resource theory of entanglement for bipartite quantum channels,
\href{https://arxiv.org/abs/1907.04181}
{arXiv:1907.04181}.

\bibitem{Regula}
B. Regula,
\href{https://doi.org/10.1088/1751-8121/aa9100}
{Convex geometry of quantum resource quantification},
J. Phys. A: Math. Theor. \textbf{51}, 045303 (2018).

\bibitem{Watrous}
J. Watrous,
\href{https://johnwatrous.com/wp-content/uploads/TQI.pdf}
{\textit{The Theory of Quantum Information}}
(Cambridge University Press, Cambridge, 2018).

\bibitem{KaoChou}
J.-Y. Kao and C.-H. Chou,
\href{https://doi.org/10.1038/s41598-020-72881-z}
{Entangling capacities and the geometry of quantum operations},
Sci. Rep. \textbf{10}, 15978 (2020).

\bibitem{WatrousSDP}
J. Watrous,
\href{https://doi.org/10.4086/toc.2009.v005a011}
{Semidefinite programs for completely bounded norms},
Theory Comput. \textbf{5}, 217 (2009).

\end{thebibliography}
